# Influence of Organic-Chain Engineering on Phase-Transition Thermodynamics and Phonon Dynamics in Mixed-Ligand 2D Perovskites

*Ariel Nonato[†‡*], Beatriz Sánchez Batalla[†], Manuel Molina-Muriel[†], Breogán Pato-Doldán[†], Rui Vilarinho[§], J. Agostinho Moreira[§], L. Claudia Gómez-Aguirre[†*]*

†Department of Thermal Energy Storage, Iberian Centre for Research in Energy Storage CIIAE, 10004 Caceres, Spain

[‡]Programa de Pós-graduação em Física, Universidade Federal do Maranhão, Campus Universitário do Bacanga, 65080-805 São Luís, Maranhão, Brazil

§IFIMUP, Institute of Physics for Advanced Materials, Nanotechnology and Photonics, Departamento de Física e Astronomia, Faculdade de Ciências, Universidade do Porto, 4169-007 Porto, Portugal

***Corresponding Author**

E-mail address: claudia.gomez@ciiae.org

E-mail address: ariel.almeida@ciiae.org

# ABSTRACT

Here, we investigate the compositional series $(DDA)_{2-n}(OA)_nCuCl_4$ (n = 2.0, 1.1, 1.0, 0.8, 0.5, and 0.0), where DDA and OA denote the dodecylammonium and octylammonium cations, respectively, to establish how the organic-sublattice composition influences structural transformations, caloric properties, and lattice dynamics. Structural and calorimetric measurements reveal composition-dependent phase transitions accompanied by marked changes in transition enthalpy and entropy, providing insight into the order–disorder character of these transformations. Temperature-dependent Raman spectroscopy reveals distinct discontinuities in the frequencies and linewidths of selected phonons at the phase transitions, with particularly pronounced effects in compositions containing longer organic chains. Since phonon linewidth is inversely proportional to the characteristic phonon lifetime, these anomalies provide a microscopic fingerprint of the changes in lattice and molecular dynamics that accompany the structural transformations. The structural changes, transition entropy, and vibrational anomalies observed across the phase transitions are consistent with substantial conformational reorganization of the organic sublattice, supporting its important role in the order–disorder behavior of these materials. These results establish organic-chain composition as an effective molecular-level parameter for tuning phase transitions and thermal properties in layered hybrid perovskites.

**Keywords**: Mixed-ligand engineering; Two-dimensional (2D) perovskites; Phase-change materials (PCMs); Caloric properties; Thermal energy storage (TES).

# TOC GRAPHICS

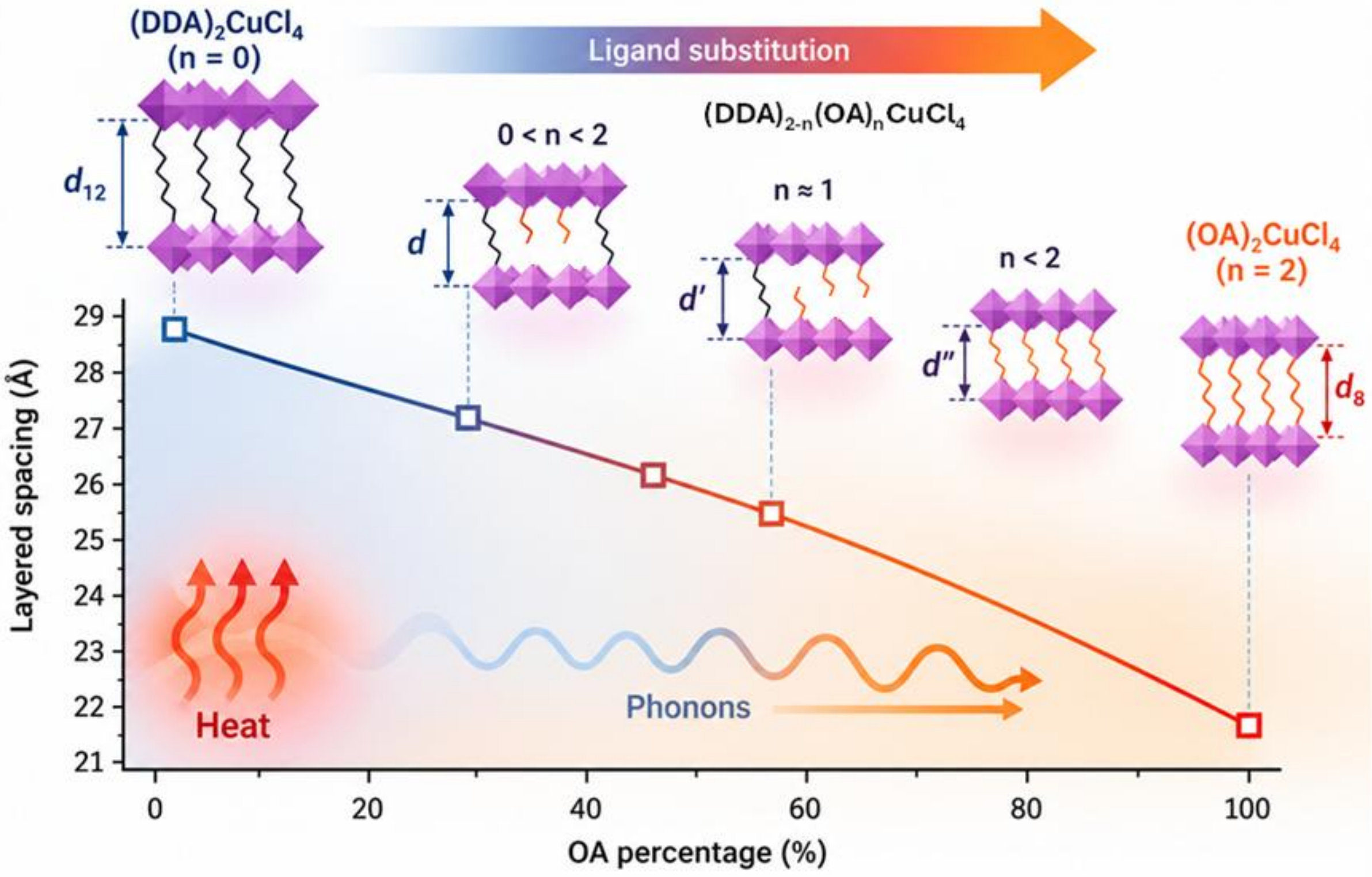

# 1. Introduction

Thermal management is increasingly becoming a critical challenge across a wide range of energy technologies. Heating and cooling together represent nearly half of global final energy use,[1] while the operation of many devices depends strongly on maintaining temperatures within a relatively narrow range. Photovoltaic (PV) modules illustrate this problem clearly. Since only part of the incident solar radiation is converted into electricity, the remaining energy is dissipated as heat, leading to an increase in cell temperature. In crystalline silicon modules, this temperature rise reduces power output by approximately 0.4-0.5% per kelvin and accelerates material degradation.[2] Similar thermal constraints are found in microelectronic devices, where temperature directly affects performance, reliability, safety, and lifetime.[3] Materials that absorb and release heat through reversible phase transitions offer a passive and energy-efficient route to thermal management. They can mitigate temperature spikes, stabilize operation around a target temperature, and temporarily store thermal energy for later use.[3–6] Among them, solid-liquid phase change materials (PCMs) represent the most established approach for passive thermal management. Owing to their high latent heat and tunable transition temperatures, they have been extensively investigated for controlling temperature fluctuations in energy systems, electronics, batteries, and PV systems.[7] Their practical implementation, however, is often hindered by leakage, volume expansion, and supercooling effects, which typically require additional encapsulation strategies.[5,6,8] Solid–solid PCMs offer an attractive alternative, as they are inherently free from these drawbacks. Because no liquid phase is formed and the volume change is negligible, the active material can be shaped, printed or embedded directly into components.[8–10] For practical use, their transition must fall within the operating window of the target device while retaining a large latent heat.[11–15]

Two-dimensional (2D) hybrid organic–inorganic perovskites constitute a particularly versatile class of solid-solid PCMs. These compounds, of general formula $A_2BX_4$, consist of sheets of corner-sharing $BX_6$ octahedra separated by bilayers of organic cations.[16] In this formula, B is a divalent metal cation, X is a halide anion ($Cl^-$, $Br^-$, or $I^-$), and A is a long-chain alkylammonium cation, $C_mH_{2m+1}NH_3^+$, which acts as the organic spacer between the inorganic layers. The ammonium head groups anchor the organic bilayers to the inorganic sheets through N–H⋯X hydrogen bonds, coupling a relatively rigid metal–halide framework with a structurally flexible organic sublattice. This combination gives rise to phase behavior that is highly sensitive to temperature and chemical composition.[17–22] Several members of this family exhibit first-order phase transitions with substantial enthalpy and entropy changes, in which the alkyl chains disorder while the inorganic framework remains crystalline, making these compounds attractive for thermal energy storage (TES) and thermal management applications.[23–26] Importantly, alkyl-chain length, conformation, packing, and dynamics strongly influence the stability of the inorganic framework and the thermodynamics of these transitions.[26–30] For example, the average enthalpy of the first transition is ~69 J $g^{-1}$ for $(DDA)_2CuCl_4$ (DDA, dodecylammonium, C12)[31,32] and ~73 J $g^{-1}$ for $(TDA)_2CuCl_4$ (TDA, tetradecylammonium, C14),[32,33] while values of ~77 and ~87 J $g^{-1}$ have been reported for $(DDA)_2MnCl_4$ and $(TDA)_2MnCl_4$ respectively.[32,34,35] Similarly, transition enthalpies of ~102 and ~104 J $g^{-1}$ have been reported for $(DDA)_2ZnCl_4$ and $(HDA)_2ZnCl_4$ (HDA, hexadecylammonium, C16),[32,36–38] respectively, whereas $(DDA)_2CoCl_4$ and $(HDA)_2CoCl_4$ exhibit values of ~78 and ~114 J $g^{-1}$ respectively.[39,40] As these examples illustrate, the transition energetics depend on both the metal and the organic spacer.[32,35,41]

Combining two spacers of different length in the same structure gives access to transition properties that no single-spacer compound provides.[26,28,42,43] in $(C_mH_{2m+1}NH_3)_2CuBr_4$ for instance, the progressive substitution of decylammonium (DA, C10) by undecylammonium (UDA, C11) lowers the transition temperature by up to ~5 K relative to $(DA)_2CuBr_4$, whereas replacing it with DDA (C12), a pair with larger chain-length mismatch, lowers it by ~25 K.[26] Mixing also substantially modifies the transition energetics, with cooling enthalpies ranging from 25 to 42.4 J $g^{-1}$ and entropy changes from 80 to 126.3 J $K^{-1}$ $kg^{-1}$, both increasing overall with the fraction of the longer-chain cation.[26] We have recently shown that this mixed-spacer (or mixed-ligand) strategy also yields tunable solid–solid transitions in Mn-based perovskites.[42] Yet the microscopic origin of these effects remains poorly understood. Diffraction and calorimetry mainly describe the average structure and the overall energy balance, and cannot readily separate how the inorganic layers, the alkyl chains and the hydrogen-bonded interface between them respond when spacers of different lengths share a lattice. As a result, it remains unclear why mixed compositions can display nonmonotonic thermodynamics or different transformation pathways.

Raman spectroscopy offers a natural complement to diffraction and calorimetry, since it simultaneously probes the inorganic and organic sublattices and the interface between them.[44] Used together, these techniques allow the local response of each component to be linked to the overall structural and thermodynamic changes. In the Raman spectra, low-frequency metal–halide modes report on the distortion and tilting of the inorganic layers. Longitudinal acoustic modes (LAMs) of the alkyl chains are sensitive to chain conformation and packing.[45] $NH_3^+$ vibrations track the N–H⋯X hydrogen bonds that anchor the organic bilayers to the inorganic layers.[27,46] Beyond peak positions, temperature-dependent linewidths contain information on anharmonic phonon damping and dynamic disorder,[47–50] effects known to be pronounced in halide perovskites.[51–54] Classic vibrational studies established the stepwise conformational disordering of alkylammonium chains in layered Cd, Pb and Cu compounds,[31,46,55–59] and Raman spectroscopy has since been used to follow order–disorder transitions in other hybrid perovskites.[60–62] However, no systematic temperature-resolved Raman study has yet been performed across a mixed-spacer composition series. Such a series is ideal for this purpose, because changing the ratio of the two spacers gradually modifies the chain packing and makes it possible to follow how each sublattice responds.

Here, we investigate mixed spacer engineering as a route to tune the phase-transition thermodynamics of 2D copper chloride perovskites. We progressively substitute DDA (C12) in $(DDA)_2CuCl_4$ with the substantially shorter octylammonium (OA, C8), forming the $(DDA)_{2-n}(OA)_nCuCl_4$ series (**Figure 1**), and combine temperature-dependent X-ray diffraction, differential scanning calorimetry and variable-temperature Raman spectroscopy. Replacing DDA with OA reduces the distance between adjacent inorganic layers by about 24% and shifts the transition temperature by about 60 K. At intermediate compositions, the multistep transformation of the end members becomes a single direct transition, and the transition enthalpy and entropy pass through a minimum near 40% OA. First-order character is retained across the whole series, and the equimolar $(DDA)(OA)CuCl_4$ composition combines a direct transition with a thermal hysteresis of only about 3 K. By following the low-frequency Cu–Cl modes, the LAMs and the $NH_3^+$ modes and their linewidths through the transitions, we show how the inorganic layers, the chain packing and the hydrogen-bonded interface each respond to composition. These results identify organic-chain packing as the key parameter controlling the transition thermodynamics and provide a microscopic basis for designing mixed-spacer layered perovskites as tunable PCMs for thermal management.

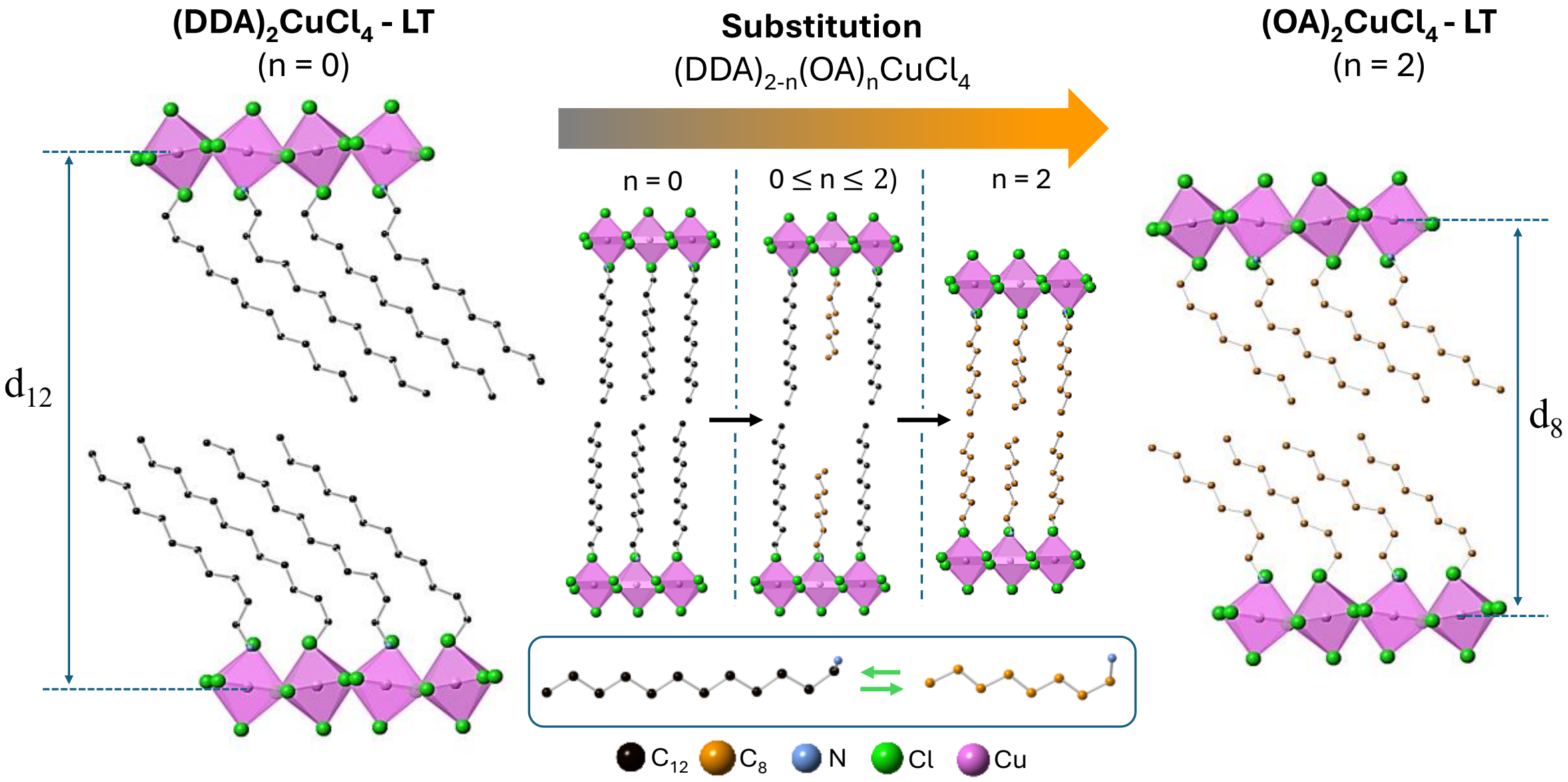

Figure 1. Schematic representation of the structural evolution from $(DDA)_2CuCl_4$ to $(OA)_2CuCl_4$ upon progressive substitution of DDA by OA, $(DDA)_{2-n}(OA)_nCuCl_4$ ($0 \leq n \leq 2$). The corresponding interlayer distances, $d_{12}$ and $d_8$, are indicated for the low temperature (LT) phases of the end members.

# 2. Results and discussions

## *2.1 Structural Characterization*

Details of the synthesis procedures and experimental methods are provided in the Supporting Information. To establish a consistent structural basis for comparison across the series, the six compositions were first examined in their low-temperature (LT) phases. The compounds crystallize in the triclinic $P-1$ space group at low temperatures, with the exception of $(OA)_2CuCl_4$, as it adopts the orthorhombic *Pbca* space group. The corresponding powder X-ray diffraction (PXRD) patterns and Le Bail fits are provided in **Figure S1** of the Supporting

Information, while the crystallographic parameters extracted from the fits are summarized in **Table 1**.

**Table 1. Selected Crystal Data for the LT Phases of $(DDA)_{2-n}(OA)_nCuCl_4$ (DDA = Dodecylammonium, C12; OA = Octylammonium, C8)**

| | $(DDA)_2CuCl_4$ | $(DDA)_{1.5}(OA)_{0.5}CuCl_4$ | $(DDA)_{1.2}(OA)_{0.8}CuCl_4$ | $(DDA)(OA)CuCl_4$ | $(DDA)_{0.9}(OA)_{1.1}CuCl_4$ | $(OA)_2CuCl_4$ |
|---|---|---|---|---|---|---|
| Crystal system | Triclinic | Triclinic | Triclinic | Triclinic | Triclinic | Orthorhombic |
| space group | *P -1* | *P -1* | *P -1* | *P -1* | *P -1* | *Pbca* |
| Temperature (K) | 243 | 243 | 243 | 243 | 243 | 243 |
| unit cell (Å) | a=7.274(14) | a=7.2653(21) | a=7.283(9) | a=7.249(9) | a=7.2504(25) | a=7.79860(22) |
| | b=7.593(15) | b=7.281(3) | b=7.21(4) | b=7.514(29) | b=7.4629(24) | b= 7.4708(8) |
| | c=29.17(6) | c=27.83(4) | c=27.0(3) | c=25.98(14) | c=25.884(29) | c=44.0862(20) |
| | α=91.88(17) | α=84.24(9) | α=83.4(8) | α=86.8(7) | α=96.83(7) | α=90 |
| | β=90.112(18) | β=91.555(32) | β=91.58(11) | β=87.42(16) | β=92.162(23) | β=90 |
| | γ=89.235(7) | γ= 96.147(7) | γ= 95.96(6) | γ=89.30(6) | γ=90.329(4) | γ=90 |
| $R_{wp}$ | 0.08 | 0.07 | 0.09 | 0.08 | 0.10 | 0.09 |
| GoF | 1.21 | 1.16 | 1.47 | 1.29 | 1.55 | 1.24 |
| Z | 2 | 2 | 2 | 2 | 2 | 4 |
| Volume ($A^3$) | 1610(10) | 1456.1(4) | 1402(4) | 1411(4) | 1389.6(4) | 2568.5(3) |
| V/Z ($A^3$) | 805(5) | 728.1(2) | 701(2) | 705.5(20) | 694.8(2) | 642.13(8) |

The good agreement between the experimental and calculated diffraction profiles supports the assigned space groups. Within the triclinic series, increasing OA incorporation induces a trend of crystal lattice contraction, as the unit-cell volume per formula unit decreases from 805(5) $Å^3$ for $(DDA)_2CuCl_4$ to 642.13(75) $Å^3$ for $(OA)_2CuCl_4$, a reduction of 20.2% **(see Figure S2**). A similar overall decreasing trend is observed for the lattice parameter $c$. Moreover, the OA content in the $(DDA)_{2-n}(OA)_nCuCl_4$ series ($0 \leq n \leq 2$) was independently estimated from the PXRD data using Vegard’s law.[63] The compositions inferred from the crystallographic analysis are consistent with those obtained independently by elemental analysis, as demonstrated by the close agreement between the theoretical and experimentally determined carbon contents (**Table S1** and **Figure S3**). This agreement provides complementary chemical and crystallographic evidence for the controlled incorporation of OA across the series.

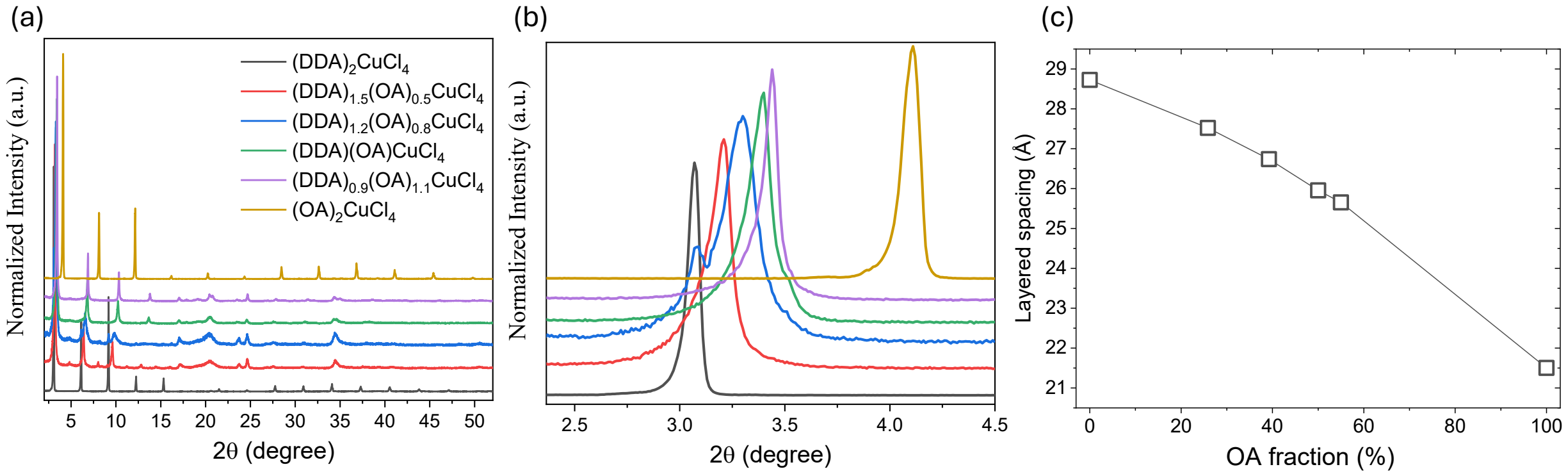

**Figure 2. (a) Powder X-ray diffraction analysis.** All powder X-ray diffraction patterns were collected at 243 K**.** Powder X-ray diffraction patterns of the $(DDA)_{2-n}(OA)_nCuCl_4$ series ($0 \leq n \leq 2$), showing the composition-dependent shift of the diffraction peaks with increasing OA content. **(b)** Zoomed-in view of the low-angle diffraction peaks in the $2\theta$ = 2.5–4.5° range, highlighting the systematic peak shift with increasing OA content. **(c)** Layered spacing of the $(DDA)_{2-n}(OA)_nCuCl_4$ samples, calculated from the low-angle diffraction peaks, plotted as a function of OA fraction.

Replacing DDA with OA progressively contracts the separation between neighboring inorganic Cu–Cl layers. This effect is clearly seen in the shift toward higher diffraction angles of the PXRD patterns collected at 243 K (Figure 2a) and in the calculated interlayer spacing plotted in **Figure 2c**. These results demonstrate that compositional substitution within the organic sublattice effectively tunes the interlayer spacing, providing a structural basis for the phase-transition and thermal energy-storage behavior discussed below.

## *2.2. Temperature-Dependent X-ray Diffraction*

To elucidate the structural evolution across the phase transitions and assess their reversibility, temperature-dependent PXRD patterns were collected during both heating and cooling for the $(DDA)_{2-n}(OA)_nCuCl_4$ (n = 0, 0.5, 0.8, 1.0, 1.1, and 2.0) series (**Figures S4–S9**).

The full set of temperature-dependent diffraction color maps collected during heating is shown in **Figure 3** showing drastic diffraction peak changes in position and intensity associated with phase transitions to the intermediate-temperature (IT) and high-temperature (HT) phases. The HT phase exhibits fewer and broader diffraction peaks, predominantly from the (00l) family, suggesting increased structural disorder consistent with a chain-melted state while preserving the layered inorganic framework.[26,64] The Le Bail fits phases are provided in **Figures S10 (a–f)** for the IT phase and **S11 (a–f)** for the HT one, with the corresponding crystallographic data summarized in **Tables S2** and **S3**, respectively. Note that not all phase transitions imply a change in crystal symmetry, as further discussed.[11,41] The PXRD patterns collected upon cooling show the recovery of the characteristic diffraction features of the initial phases for all compositions, confirming the reversibility of the structural transformations.

In layered alkylammonium halides, such phase transitions generally involve coupled reorganizations of the organic and inorganic sublattices, affecting layer stacking, lattice parameters, and intermolecular interactions. At the molecular level, previous studies have shown that these transformations may involve thermally activated trans–gauche transitions within the hydrocarbon chains and reorientation of the ammonium headgroups, accompanied by modifications in hydrogen-bonding interactions with the halide framework and distortions of the inorganic octahedra.[31,65]

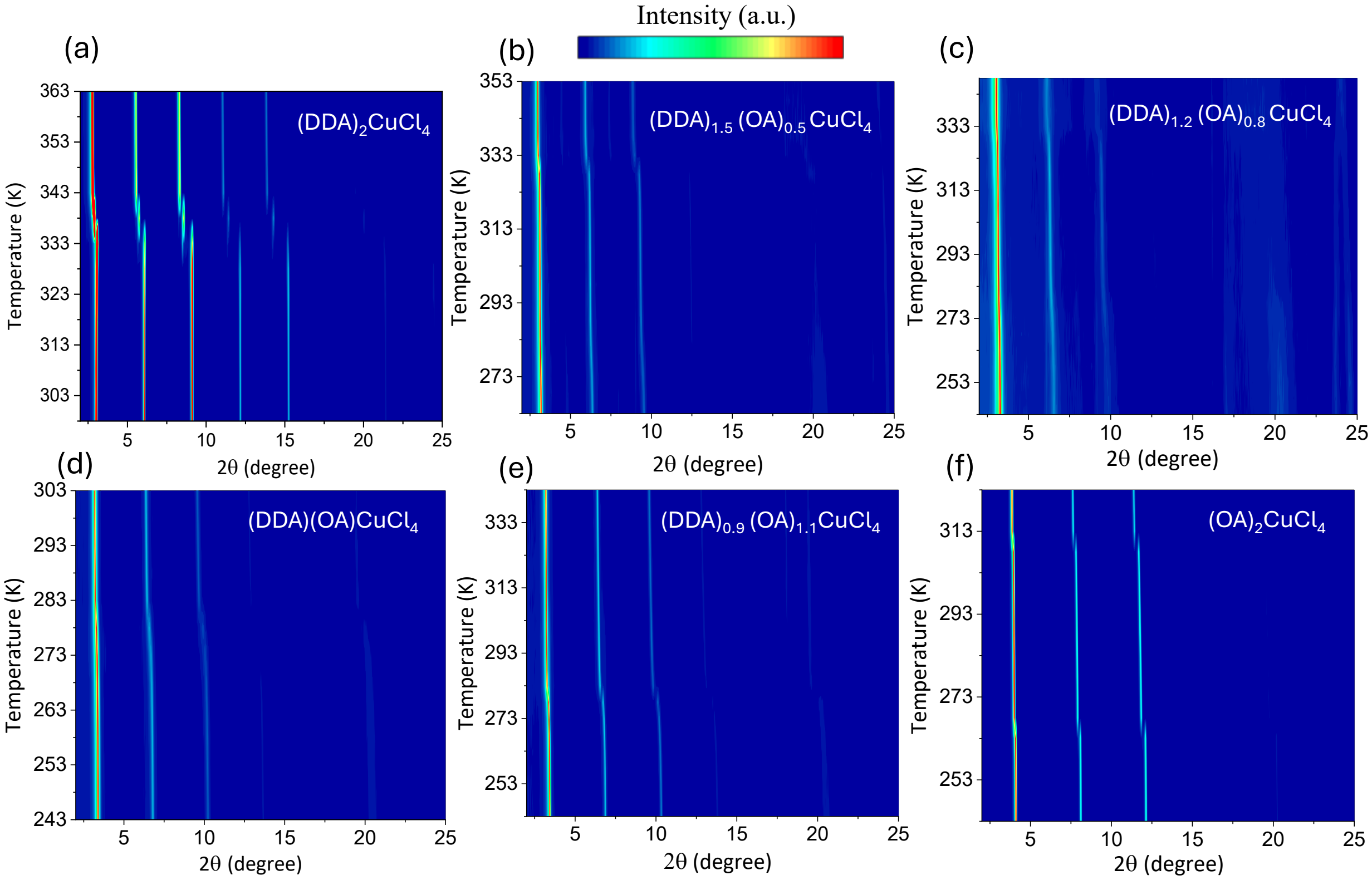

**Figure 3.** Temperature-dependent PXRD patterns collected during heating in the 2θ range from 2° to 25° of (a) $(DDA)_2CuCl_4$, (b) $(DDA)_{1.5}(OA)_{0.5}CuCl_4$, (c) $(DDA)_{1.2}(OA)_{0.8}CuCl_4$, (d) $(DDA)(OA)CuCl_4$, (e) $(DDA)_{0.9}(OA)_{1.1}CuCl_4$, and (f) $(OA)_2CuCl_4$.

The temperature-dependent PXRD patterns of the DDA end-member, $(DDA)_2CuCl_4$ (**Figure 3a**), reveal a clear sequence of structural transformations upon heating. Below 328 K, the diffraction patterns are consistent with the LT phase, characterized by a triclinic structure with the $P-1$ space group. Approaching the LT-to-IT transition at 328 K, reflections characteristic of the monoclinic $P2_1/c$ phase emerge. In the IT region, the diffraction pattern is predominantly described by the monoclinic $P2_1/c$ phase, while weak reflections associated with the orthorhombic $Cmca$ phase remain detectable, indicating the presence of traces of the orthorhombic phase rather than a distinct second phase-transition region (see **Figure S10a**). Above 338 K, the diffraction pattern evolves into the HT phase, characterized by the orthorhombic $Cmca$ space group. This phase sequence is in good agreement with previous reports.[10] The characteristic reflections supporting these phase assignments and the two coexistence regions are more clearly resolved in **Figure S4**.

These structural transformations are also reflected in the temperature evolution of the interlayer distance (**Figure S12a**). A pronounced change in the interlayer spacing is observed across the LT–IT–HT transition region, with the largest expansion occurring upon entering the HT phase, providing a direct measure of the structural reorganization of the layered framework. Interestingly, within the LT phase, the interlayer spacing exhibits a negative thermal expansion, becoming more pronounced on approaching the LT–IT transition, suggesting structural adjustments preceding the phase transformation (**Figure S12a**).

A similar structural evolution is observed for the $(DDA)_{1.5}(OA)_{0.5}CuCl_4$ and $(DDA)_{1.2}(OA)_{0.8}CuCl_4$ samples (**Figures 3b** and **3c**, respectively). Both compositions undergo an isostructural transition to the IT phase at 278 K, without discontinuity in the interlayer distance (**Figures S12b** and **S12c**), followed by a more pronounced transition to the HT phase at 323 K.[31] At higher temperatures, however, clear changes in the diffraction patterns are observed, and the HT phases can be indexed in the orthorhombic $Cmca$ space group. This transition is accompanied by a marked increase in the interlayer distance (**Figures S12b** and **S12c**), consistent with a more substantial structural reorganization of the layered framework. The transitions in these compounds are also reversible upon cooling (**Figures S5–S6**).

In contrast to the preceding compositions, $(DDA)(OA)CuCl_4$ and $(DDA)_{0.9}(OA)_{1.1}CuCl_4$ (**Figures 3d and 3e**, respectively) display a simpler temperature-dependent structural behavior, with only one transition from the triclinic $P-1$ LT phase to the orthorhombic $Cmca$ HT phase **(Figures S11d-S11e)**, at approximately 278 K for both compounds. This structural transformation is also seen by the pronounced discontinuous increase of the interlayer distance observed around 278 K, indicating a substantial reorganization of the layered structure (**Figures S12d** and **S12e**). This transition is also reversible upon cooling in both compounds (**Figures S7–S8**).

Finally, the OA end-member, $(OA)_2CuCl_4$ (**Figure 3f**), exhibits two well-defined structural transitions at 268 and 308 K. The first transition occurs from the orthorhombic $Pbca$ LT phase to the triclinic $P-1$ IT phase. The second transition leads to the orthorhombic $Cmca$ HT phase, and further supported by the corresponding Le Bail fit (**Figure S11f)**. These transitions are also observed in temperature dependence of the interlayer distance (**Figure S12f**), with distinct discontinuities observed at 268 and 308 K**.** To provide an overall view of the structural behavior across the entire compositional series, **Figure 4** summarizes the structural phase sequencies of the $(DDA)_{2-n}(OA)_nCuCl_4$ compounds, highlighting the progressive changes in the phase-transition sequence and transition temperatures with composition.

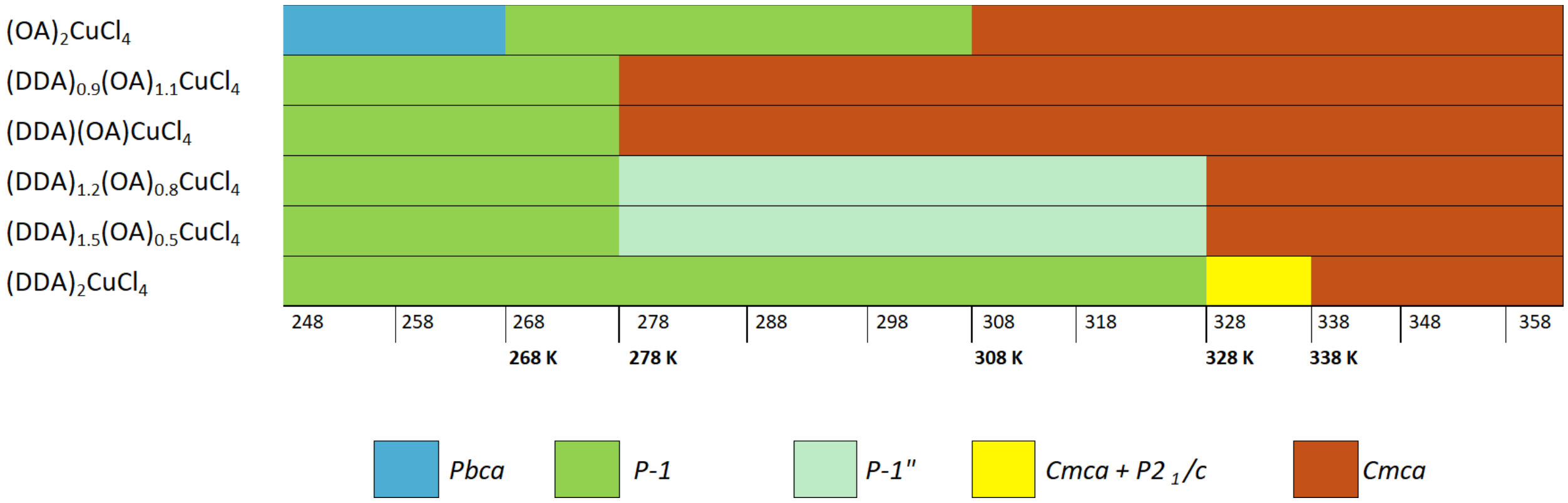

**Figure 4.** Schematic representation of the temperature-dependent structural phase evolution of the $(DDA)_{2-n}(OA)_nCuCl_4$ (n = 0, 0.5, 0.8, 1.0, 1.1, and 2.0). $P-1$ and $P-1"$ denote isostructural phases with the same triclinic symmetry but distinguishable structural states.

### *2.3 Temperature-Dependent Raman Spectra*

The relevant spectral ranges of the unpolarized Raman spectra recorded at 233 K, in the LT phase, are presented in **Figure 5a**, while the complete spectra are provided in **Figures S13–S17** of the Supporting Information. The overall spectral profiles of the mixed DDA/OA compositions remain broadly similar to that of the DDA end member, whereas $(OA)_2CuCl_4$ exhibits additional Raman bands due to its different space group. For the first set, distinct vibrations are observed in the low-wavenumber region, including Cu–Cl stretching vibrations at approximately 170–180 $cm^{-1}$ and the longitudinal acoustic mode (LAM) around 210–248 $cm^{-1}$.[45] It should be clarified that LAM refers to a collective longitudinal vibration confined along the finite alkyl chain, rather than to a conventional longitudinal acoustic phonon of the crystal lattice. The band around 891 $cm^{-1}$ is assigned to terminal C–C stretching vibrations.[31,44] Above 1000 $cm^{-1}$, characteristic bands associated with C–C vibrations (1062 and 1139 $cm^{-1}$) are observed, together with a band around 1300 $cm^{-1}$ assigned to C–H twisting vibrations and C–H bending modes (1400–1500 $cm^{-1}$), while the bands around 1600 $cm^{-1}$ are associated with $NH_3$ bending vibrations.[23,45,46,55,56]

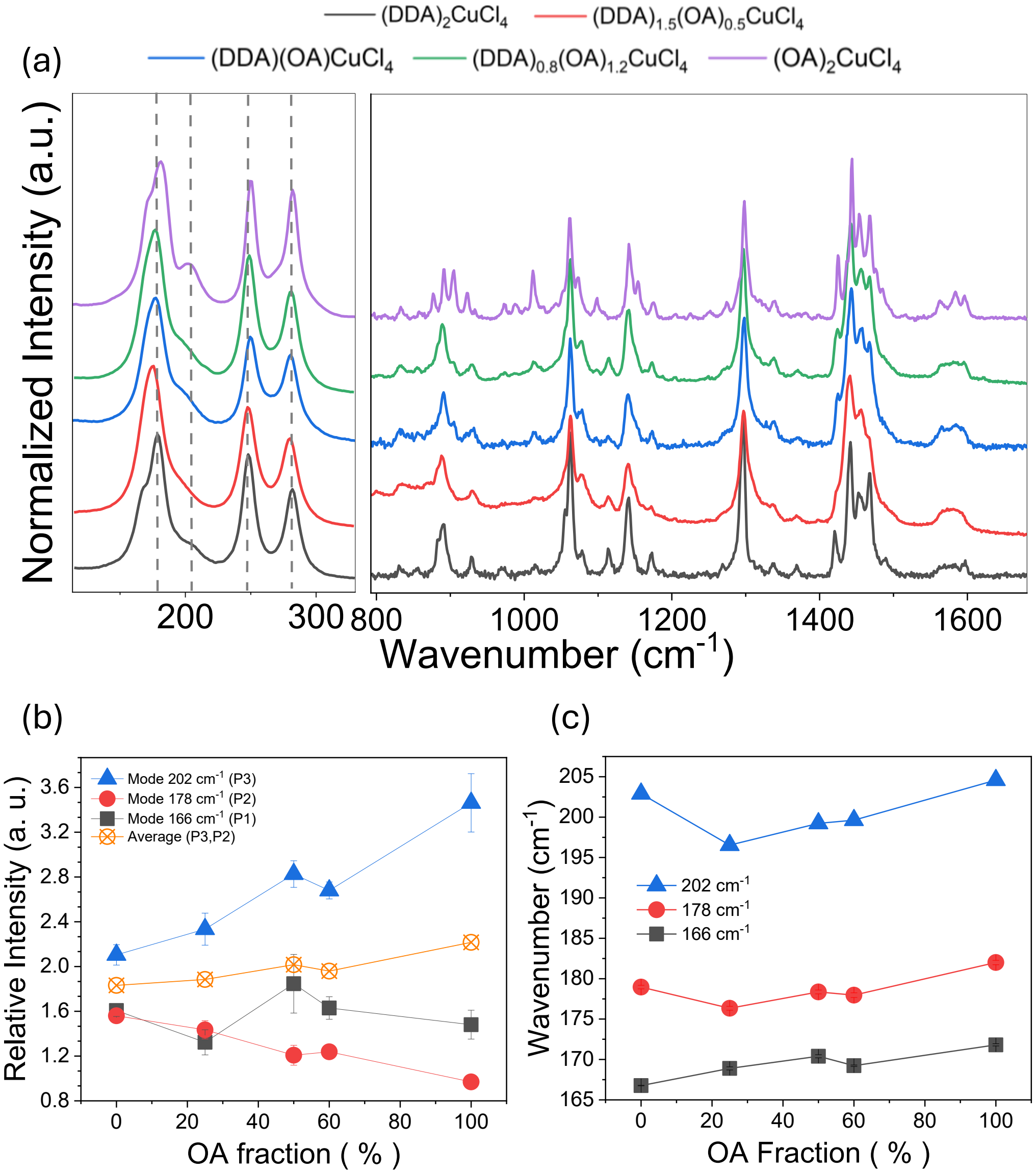

**Figure 5.** Composition-dependent Raman response of the $(DDA)_{2-n}(OA)_nCuCl_4$ series in the (LT phase at 233 K. **(a)** Raman spectra in the low- (100–330 $cm^{-1}$) and higher-wavenumber (800–1650 $cm^{-1}$) regions. Dashed lines highlight the evolution of selected low-frequency modes, while orange inverted triangles indicate additional Raman features observed for the OA-rich end member. **(b)** Relative intensities with respect to the Raman mode at approximately 280 $cm^{-1}$ **(c)** Raman shifts

of the selected modes initially located at approximately 166, 178, and 202 $cm^{-1}$ as a function of OA fraction.

The compositional dependence of the low-wavenumber modes (100–210 $cm^{-1}$) is summarized in **Figures 5b and 5c**. The relative intensities of the modes near 178 (P2) and 202 $cm^{-1}$ (P3) exhibit opposite trends with increasing OA fraction, with the former showing a progressive decrease and the latter an overall increase, whereas the mode near 166 $cm^{-1}$ (P1) fluctuates without a clear systematic trend (**Figure 5b**). Despite the opposite intensity trends of the P3 and P2 modes, their average intensity remains relatively stable, suggesting spectral weight transfer between these modes as the OA fraction increases. Regarding the mode frequencies, the 178, 202, and 166 $cm^{-1}$ modes exhibit maximum frequency variations ($\Delta\omega = \omega_{max} - \omega_{min}$) of approximately 4, 8, and 4 $cm^{-1}$, respectively, across the investigated compositions (**Figure 5c**). The 178 and 202 $cm^{-1}$ modes initially shift to lower wavenumbers between 0 and 20% OA, followed by an overall upshift with further OA incorporation. These shifts indicate a slight modification of the inorganic layer.[23]

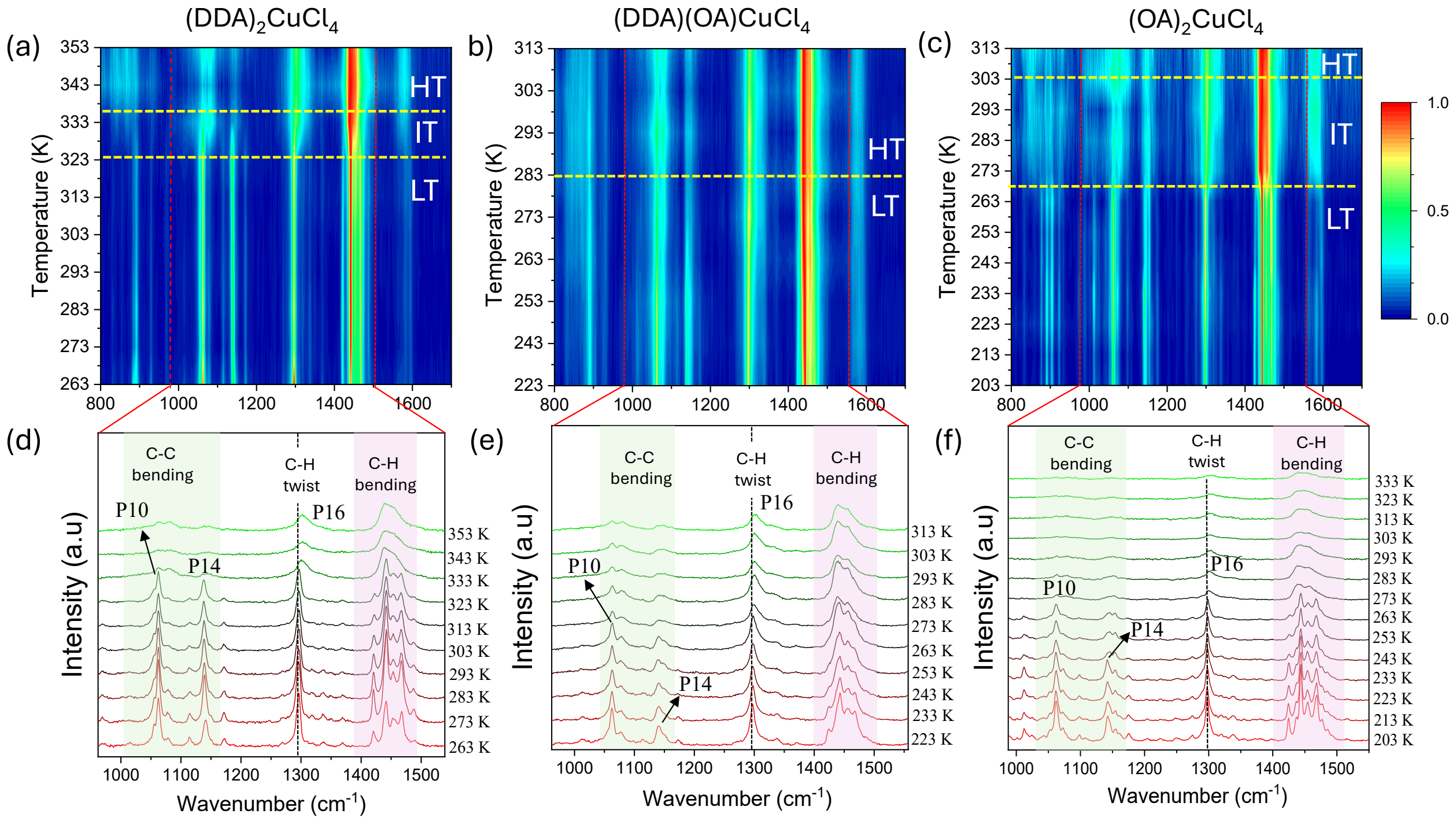

**Figure 6.** Temperature-dependent Raman spectra of the $(DDA)_{2-n}(OA)_nCuCl_4$ series. **(a–c)** Two-dimensional Raman intensity maps as a function of temperature and wavenumber. The yellow dashed lines indicate the transition between the LT and HT phases. **(d–f)** Representative Raman spectra collected at selected temperatures, showing the spectral evolution across the phase transition. The shaded regions highlight the main vibrational contributions assigned to C–C bending, C–H twisting, and C–H bending modes. Arrows and labels indicate characteristic spectral features and their temperature-dependent evolution.

**Figure 6** presents the temperature-dependent Raman spectra of the 0, 50, and 100% OA compositions, focusing on the vibrational region associated with the molecular sublattice, where pronounced spectral changes are observed across the LT, IT, and HT structural regimes and their corresponding phase transitions.[23] These changes are most prominent in the P10, P14, and P16 modes, assigned to C–C bending and C–H twisting vibrations, respectively, highlighted in **Figure 6**. In the LT phase, the main vibrational features remain comparatively well defined. Upon heating across the phase-transition temperature, substantial changes in their intensity and spectral profile are observed in the HT phase. In particular, the C–C bending region exhibits a marked loss of spectral definition and intensity, with the P10 and P14 modes showing an abrupt decrease in intensity. These spectral modifications reflect the conformational disorder of the alkyl chains. The pronounced changes in intensity and spectral profile observed in the C–H bending modes across the HT phase transition provide spectroscopic evidence of a substantial reorganization of the organic sublattice.[66] Previous studies on related layered hybrid compounds have shown that thermally activated rotations around C–C bonds promote trans–gauche conformational changes in the hydrocarbon chains, leading to the formation of conformational defects (kink defects) an increased conformational disorder.[66,67] As temperature increases, these molecular rearrangements become progressively more pronounced, favoring the development of a chain-melted (molten-like) state in the high-temperature (HT) $Cmca$ phase. In this phase, the hydrocarbon chains exhibit substantial conformational freedom, with the coexistence of different trans and gauche conformations, while the layered crystalline framework remains largely preserved.[26,64] This interpretation is consistent with our temperature-dependent XRPD observations, which indicate the persistence of the layered crystalline structure in the HT phase. Accordingly, the abrupt spectral changes observed near the critical temperature are consistent with a cooperative order–disorder transformation involving extensive conformational reorganization of the organic sublattice, rather than merely a gradual increase in the population of gauche conformations. Such reorganization may also modify the organic–inorganic coupling mediated by the N–H⋯Cl hydrogen-bonding network. This is supported by the abrupt redshift and broadening of the $NH_3^+$-related vibrational modes across the phase transition in both end members ($(OA)_2CuCl_4$ and $(DDA)_2CuCl_4$), suggesting a discontinuous change in the local hydrogen-bonding environment accompanying the structural rearrangement (**Figures S18a-i**).[68] These modifications may, in turn, influence the interactions between the organic sublattice and the inorganic $CuCl_4^{2-}$ units.[31] Nevertheless, the extent to which this process involves distortions of the inorganic framework cannot be established from the present spectroscopic observations alone.

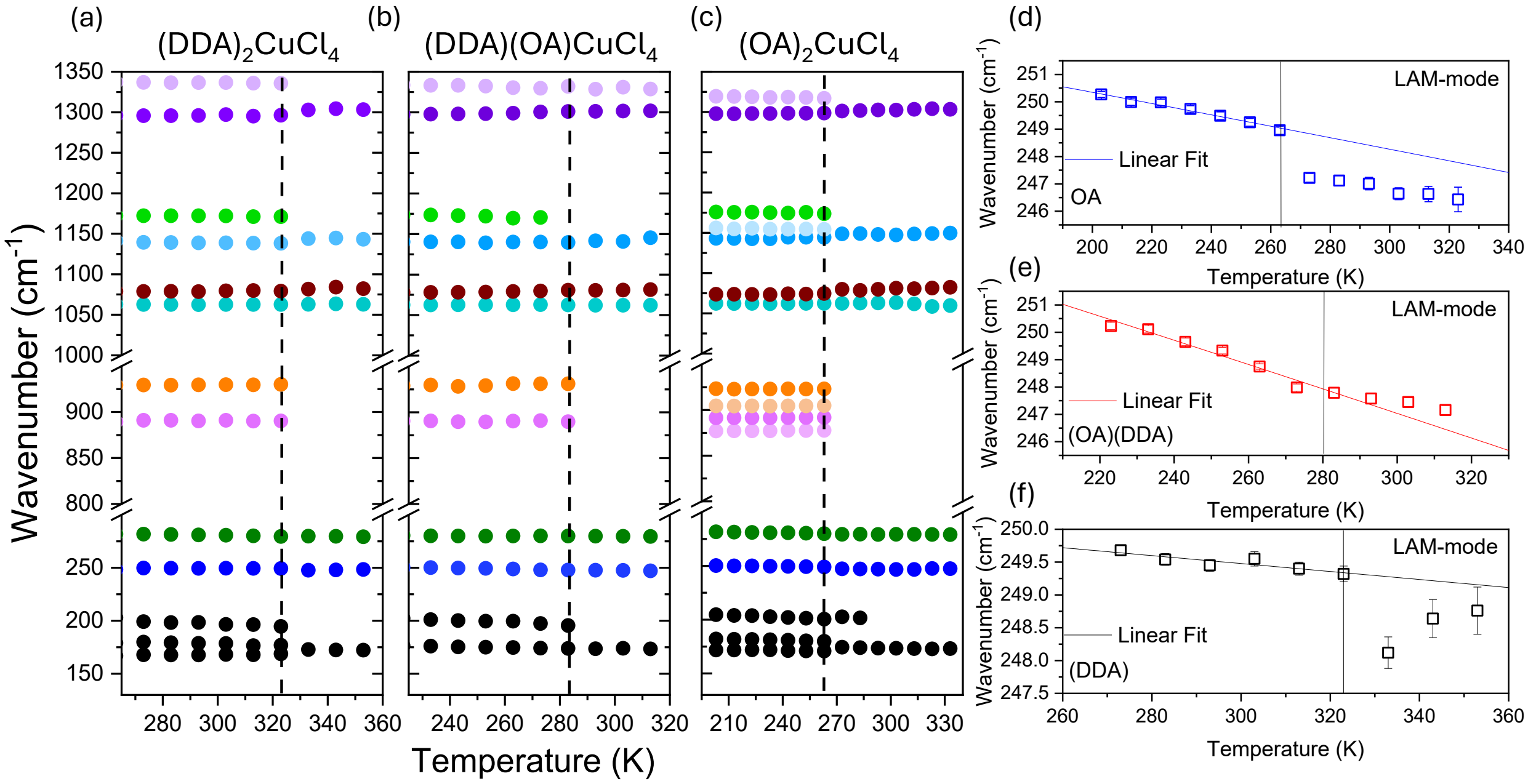

**Figure 7**. Temperature evolution of the Raman mode wavenumber for **(a)** $(DDA)_2CuCl_4$, **(b)** $(DDA)(OA)CuCl_4$, and **(c)** $(OA)_2CuCl_4$. Vertical dashed lines indicate the corresponding phase-transition temperatures. (d–f) Temperature dependence of the selected LAM for (d) $(OA)_2CuCl_4$, (e) $(DDA)(OA)CuCl_4$, and (f) $(DDA)_2CuCl_4$. Solid lines represent linear fits to the data within the LT regime.

To further investigate the temperature-dependent evolution of the lattice vibrational dynamics, the Raman mode wavenumbers were tracked for the three Cu-based compositions, as shown in **Figures 7(a–c).** During heating, within each structural phase the modes soften due to thermal expansion, with temperature anomalies near the transition temperatures, particularly the LAM (see **Figure 7d**), which reflects changes in the collective dynamics of the organic sublattice. In addition, in the 100–300 $cm^{-1}$ range (**Figures S13–S17)**, the wavenumber difference of the modes at 250 and 282 $cm^{-1}$ ($\Delta\omega$) exhibits a clear change at the IT/LT-HT transition each compound (**Figure S19**), providing a sensitive vibrational marker of the associated symmetry change.

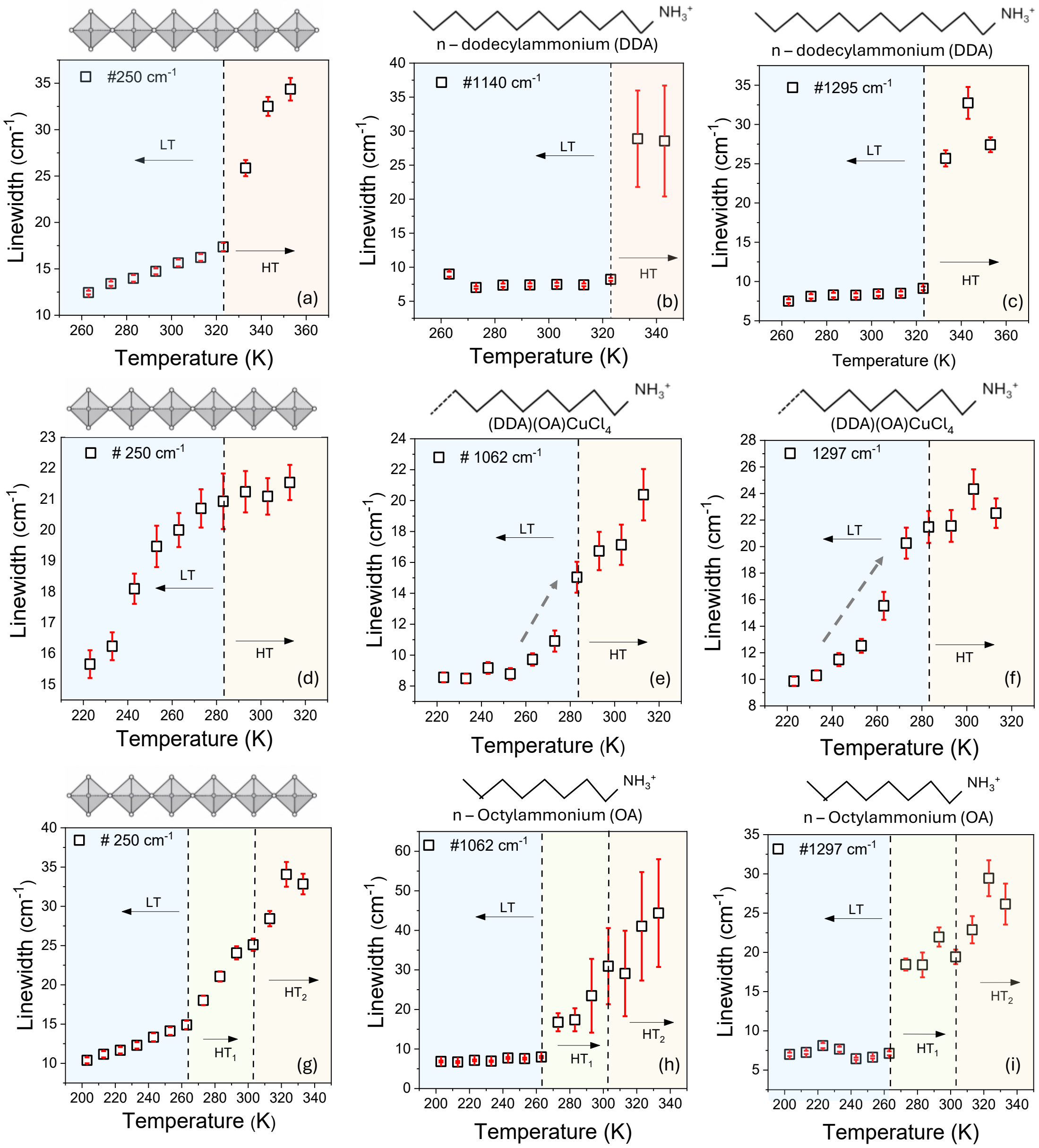

**Figure 8**. Temperature dependence of the Raman linewidth for $(DDA)_2CuCl_4$ (top), $(DDA)(OA)CuCl_4$ (middle), and $(OA)_2CuCl_4$ (bottom). The left, middle, and right columns correspond to the Raman modes near 250, 1062–1140, and 1295–1297 $cm^{-1}$, respectively. Vertical dashed lines mark the phase transitions.

The temperature dependence of the linewidths of selected Raman modes is shown in **Figure 8**. For $(DDA)_2CuCl_4$ (**Figures 8a–c**), the 250 $cm^{-1}$ mode exhibits the expected gradual broadening upon heating within the LT phase, whereas the linewidths of the organic-chain modes P14 and P16 remain essentially temperature-independent below Tc. More importantly, all monitored modes exhibit clear linewidth discontinuities at the LT–HT transition, indicating an abrupt change in phonon lifetimes associated with the structural transformation.[53] A similar overall behavior is observed for the OA-containing compositions. In $(DDA)(OA)CuCl_4$ (**Figures 8d–f**), the monitored modes progressively broaden upon heating and show a marked increase at the LT–HT transition. For $(OA)_2CuCl_4$ (**Figures 8g–i**), clear linewidth discontinuities occur at the LT–$HT_1$ transition, with changes of approximately 7 and 11 $cm^{-1}$ for the 1062 $cm^{-1}$ (P10) and 1297 $cm^{-1}$ (P16) modes, respectively, compared with ~21 and 23 $cm^{-1}$ for the corresponding C12-chain modes. Additional, less sharply defined anomalies are observed around the $HT_1$–$HT_2$ transition. Overall, these composition-dependent linewidth changes show that shortening the organic spacer modifies the response of the organic sublattice to the structural transitions, while the correlated anomalies of organic- and inorganic-related modes indicate their coupled response to the structural transformations, consistent with observations in related hybrid systems.[54]

### *2.4. Calorimetric Analysis—DSC*

**Figure 9a** shows the temperature-dependent DSC heat-flow curves of the $(DDA)_{2-n}(OA)_nCuCl_4$ series during heating and cooling. The end-member compounds exhibit two well-resolved endothermic peaks upon heating, with corresponding exothermic features upon cooling, corroborating the multistep structural evolution and temperature intervals previously identified by temperature-dependent PXRD, adding information regarding the thermal hysteresis of these transitions. With increasing OA content, the calorimetric response progressively evolves. For $(DDA)_{1.5}(OA)_{0.5}CuCl_4$ and $(DDA)_{1.2}(OA)_{0.8}CuCl_4$, the calorimetric feature associated with the first structural transition becomes barely discernible (**Figure S20**), whereas $(DDA)(OA)CuCl_4$ and $(DDA)_{0.9}(OA)_{1.1}CuCl_4$ exhibit a single dominant calorimetric transition, consistent with the direct LT-to-HT structural transformation identified by PXRD. These changes in the shape and number of the calorimetric features indicate a substantial modification of the transformation pathway upon OA substitution, whose thermodynamic evolution can be more clearly visualized through the temperature dependence of the cumulative entropy change discussed below.

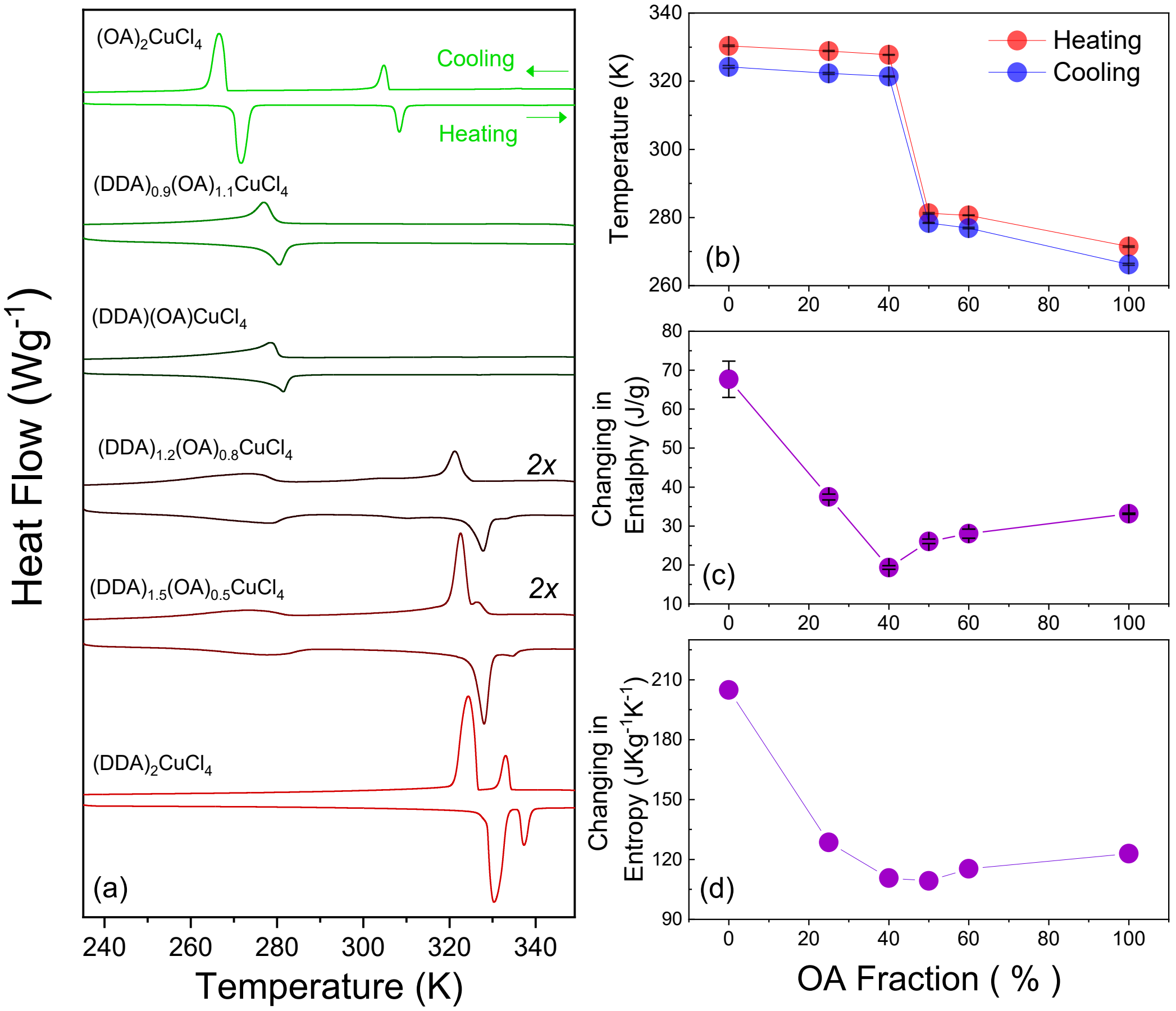

**Figure 9**. Phase-transition behavior of the $(DDA)_{2-n}(OA)_nCuCl_4$ (n = 0, 0.5, 0.8, 1.0, 1.1, and 2.0) 2D copper chloride perovskites. (b) Phase-transition temperature ($T_{trans}$), (c) transition enthalpy ($\Delta H_{trans}$), and (d) transition entropy ($\Delta S_{trans}$) as a function of composition. The error bars represent the standard deviation of three DSC traces. The DSC curves marked with ‘*2×*’ were vertically magnified by a factor of two to improve the visibility of the thermal transitions.

To assess the thermodynamic character of these transformations quantitatively, the transition enthalpy was obtained by integration of the baseline-corrected DSC signal, while the corresponding entropy change was determined from $\Delta S_{\text{trans}} = \int (dH/dT)/T \, dT$. **Figure S21** presents the cumulative transition entropy, $\Delta S_{\text{cum}}(T)$, as a function of temperature during heating and cooling. While for the end members the entropy changes occur as discrete calorimetric through sharp and well-defined steps, for the mixed OA/DDA compositions the entropy changes are progressively accumulated over a broader temperature interval describing smooth steps, during both cooling and heating. Such behavior is reminiscent of the progressive conformational disordering commonly associated with alkyl-chain melting and suggests that, in the mixed compositions, conformational rearrangements of the organic chains may increasingly contribute to the transformation before the main structural transition is completed.[57,69]

Still, all transitions are of first-order, since they present a finite transition enthalpy ($\Delta H_{\text{trans}} \neq 0$) and thermal hysteresis. The thermodynamic parameters show a similarly pronounced compositional evolution (**Figures 9c,d** and **Table S4**). Both $\Delta H_{\text{trans}}$ and $\Delta S_{\text{trans}}$ decrease with OA incorporation, reaching minimum values at approximately 40% OA, before increasing toward the OA-rich end member. For the pure OACu end member, $\Delta H_{\text{trans}} = 33.1 \pm 0.2$ J $g^{-1}$, in agreement with the previously reported value of approximately 35.0 J $g^{-1}$.[64] The thermal hysteresis is more pronounced for OA fractions up to 40% with 6-7 K, with a strong reduction for the equimolar $(DDA)(OA)CuCl_4$ composition, which exhibits a very small thermal hysteresis of approximately 3 K, increasing again up to 5 K for OA fractions up to 100% (**Figure S22**). The minimum in $\Delta H_{\text{trans}}$ and $\Delta S_{\text{trans}}$ at intermediate compositions indicates a reduced thermodynamic contrast between the LT and HT states and is consistent with changes in molecular packing within the organic bilayers, where local deviations of the OA chains from the ideal all-trans conformation can modify packing efficiency and van der Waals interactions.[23,26] Such narrow hysteresis for the equimolar composition is particularly attractive for repeated thermal cycling in phase-change energy-storage materials.[8,70]

A simple configurational-entropy estimate, $\Delta S_c = R \ln(3^{n-2})$,[10] yields approximately 160 and 118 J $K^{-1}$ $kg^{-1}$ for the C12 (DDA) and C8 (OA) end members, respectively. While the estimated value for OA is close to the experimental $\Delta S_{\text{trans}}$ of 112 J $K^{-1}$ $kg^{-1}$, the experimental value for DDA (204 J $K^{-1}$ $kg^{-1}$) substantially exceeds the configurational estimate, suggesting that conformational disorder provides a major contribution to the transition entropy, while additional structural degrees of freedom are particularly relevant for DDA. Together with the evolution from sharply defined to more broadly distributed entropy changes, these results point to a composition-dependent change in the transformation regime rather than a simple shift of the transition temperature.[49,71–73] Overall, these findings highlight the central role of organic-chain packing in tuning the phase-transition thermodynamics and the potential of mixed-organic layered hybrid perovskites as tunable phase-change materials.[58,59,74]

## *2.5. Linking Vibrational Dynamics and Transition Thermodynamics*

Taken together, the Raman and calorimetric data provide a consistent picture of how spacer mixing reshapes the transition. In $(DDA)_2CuCl_4$, the linewidths of the organic-chain modes remain essentially temperature-independent within the LT phase and increase abruptly by ~21–23 $cm^{-1}$ at the transition, indicating that the alkyl chains stay well ordered until the transformation sets in and then disorder cooperatively. This behavior matches the sharp, step-like entropy changes observed by DSC and the large transition entropy of this end member. In the equimolar $(DDA)(OA)CuCl_4$ composition, by contrast, the same modes broaden progressively upon heating within the LT phase, before the transition is reached. Since phonon linewidths reflect anharmonic damping and dynamic disorder, this pre-transitional broadening indicates that part of the conformational disorder is already acquired below the transition temperature. Consistently, the cumulative entropy of the mixed compositions builds up over a broader temperature interval (**Figure S21**), and a smaller entropy change occurs at the transition itself. Accommodating chains of markedly different length within the same bilayer therefore appears to lower the degree of order of the LT phase, reducing the thermodynamic contrast between the LT and HT states and giving rise to the minimum in $\Delta H_{trans}$ and $\Delta S_{trans}$ at intermediate compositions. A smaller structural and conformational difference between the two phases may also lower the barrier to the transformation, which would be consistent with the narrow thermal hysteresis of the equimolar composition. For the OA end member, the smaller linewidth discontinuities (~7–11 $cm^{-1}$) are in line with the lower transition entropy associated with the shorter chains. Extending the temperature-dependent Raman analysis to the compositions closest to the enthalpy minimum would allow this correlation to be tested quantitatively.

# 3. Conclusions

In this work, we have shown that mixing organic spacers of markedly different length provides an effective handle on the phase-transition behavior of layered copper chloride perovskites. Across the $(DDA)_{2-n}(OA)_nCuCl_4$ series, replacing DDA (C12) with the shorter OA (C8) spacer produces a pronounced structural contraction, reducing the interlayer distance by approximately 24% across the series, shifts the transition temperature by about 60 K, and converts the multistep transformation of the end members into a single, direct triclinic-to-orthorhombic transition at intermediate compositions. The transition enthalpy and entropy do not interpolate between those of the end members but pass through a minimum near 40% OA, in contrast to the monotonic trends reported for spacer pairs with a smaller chain-length mismatch. First-order character is nevertheless retained throughout, and the equimolar $(DDA)(OA)CuCl_4$ composition combines a direct transition with a thermal hysteresis of only ~3 K.

Temperature-dependent Raman spectroscopy identifies the organic sublattice as the main driver of thse changes. The abrupt loss of definition of the C-C and C-H modes and the discontinuities in their linewidths linewidths at the transition reveal a cooperative conformational disordering of the alkyl chains, which is more pronounced for the longer DDA chains. The accompanying redshift and broadening of the $NH_3^+$-related vibrational modes across the phase transitions in both end members further suggest changes in the N–H···Cl hydrogen-bonding environment, highlighting its involvement in the organic–inorganic coupling during structural reorganization. Together, with the composition-dependent transition entropy, these observations indicate that chain packing and the hydrogen-bonded interface play a central role in governing the transition energetics.

Because the transitions of this series fall between about 5 and 65 °C, the operating window of PV modules, and electronics, mixed-ligand engineering offers a practical route to place a solid–solid transition where a given thermal-management application requires it, while preserving a usable latent heat and a narrow hysteresis. More broadly, linking vibrational signatures of the organic sublattice to the macroscopic transition thermodynamics establishes a molecular-level design principle for layered hybrid phase change materials.

## ASSOCIATED CONTENT

**Supporting Information**. The Supporting Information is available free of charge on the ACS Publications website. Materials and methods (synthesis, elemental analysis, powder X-ray diffraction, differential scanning calorimetry and Raman spectroscopy); complementary crystallographic data; temperature-dependent powder X-ray diffraction patterns; DSC curves, transition thermodynamic values and cumulative transition entropies of the $(DDA)_{2-n}(OA)_nCuCl_4$ series; additional Raman spectra and fitting results (PDF).

## AUTHOR INFORMATION

### Corresponding Author

L. Claudia Gómez-Aguirre − Department of Thermal Energy Storage, Iberian Centre for Research in Energy Storage CIIAE, 10004 Caceres, Spain.

Orcid: https://orcid.org/0000-0001-8822-0910

Email: claudia.gomez@ciiae.org

A. Nonato − Department of Thermal Energy Storage, Iberian Centre for Research in Energy Storage CIIAE, 10004 Caceres, Spain.

− Programa de Pós-graduação em Física, Universidade Federal do Maranhão, Campus Universitário do Bacanga, São Luís, Maranhão 65080-805, Brazil.

Orcid: https://orcid.org/0000-0002-3747-0482

Email: ariel.nonato@ufma.br

### Authors

Beatriz Sánchez Batalla − Department of Thermal Energy Storage, Iberian Centre for Research in Energy Storage CIIAE, 10004 Caceres, Spain.

Orcid: https://orcid.org/0009-0005-7583-0679

Breogán Pato-Doldán − Department of Thermal Energy Storage, Iberian Centre for Research in Energy Storage CIIAE, 10004 Caceres, Spain.

Orcid: https://orcid.org/0000-0003-2302-8623

Manuel Molina-Muriel − Department of Thermal Energy Storage, Iberian Centre for Research in Energy Storage CIIAE, 10004 Caceres, Spain.

Orcid: https://orcid.org/0000-0001-9295-2807

Rui Vilarinho − IFIMUP– Institute of Physics for Advanced Materials, Nanotechnology and Photonics, Department of Physics and Astronomy, Faculty of Sciences of University of Porto, Rua do Campo Alegre, 687, 4169-007 Porto, Portugal.

Orcid: https://orcid.org/0000-0001-6104-9834

Joaquim Agostinho Moreira − IFIMUP– Institute of Physics for Advanced Materials, Nanotechnology and Photonics, Department of Physics and Astronomy, Faculty of Sciences of University of Porto, Rua do Campo Alegre, 687, 4169-007 Porto, Portugal.

Orcid: https://orcid.org/0000-0003-4659-7503

## Author Contributions

The manuscript was written through contributions of all authors. All authors have given approval to the final version of the manuscript.

## Funding Sources

The Article Processing Charge for the publication of this research was funded by the Coordination for the Improvement of Higher Education Personnel- CAPES (ROR identifier: 00x0ma614).

## Notes

The authors declare no competing financial interest.

## ACKNOWLEDGMENT

Ariel Nonato acknowledges financial support from the Talent4Iberia Project (Grant No. 101128265, MSCA-COFUND 2022), funded under the Horizon Europe Programme. This work has received funding from the European Union's Horizon Europe research and innovation programme through the European Innovation Council (EIC) Pathfinder Challenges project SPARK-e (Solid-state PCMs for Advanced energy Recovery and Key thermal control in electronics; Grant Agreement No. 101221862). Views and opinions expressed are however those of the authors only and do not necessarily reflect those of the European Union or the European Innovation Council and SMEs Executive Agency (EISMEA); neither the European Union nor the granting authority can be held responsible for them. This work was co-funded by the European Union through the European Regional Development Fund (ERDF/FEDER) and by the Regional Government of Extremadura through the SOLTERM project (Ref. EE25073). This work was partially supported by the Spanish Ministry of Science, Innovation and Universities and the Regional Government of Extremadura through the CIIAE Unit. We acknowledge the support of the INCT project Advanced Quantum Materials, involving the Brazilian agencies CNPq (Proc. 408766/2024-7), FAPESP (Proc. 2025/27091-3), and CAPES (Financial code 001). Claude (Anthropic) was used to assist with language editing of the Introduction. All data, experimental work and scientific interpretation are the authors' own; the authors reviewed and edited all text and verified all references, and take full responsibility for the content of this article.

## ABBREVIATIONS

2D, Two-dimensional; DA, Decylammonium; DDA, Dodecylammonium; DSC, Differential scanning calorimetry; HDA, Hexadecylammonium; HT, High-temperature phase; IT, Intermediate-temperature phase; LAM, Longitudinal acoustic mode; LT, Low-temperature phase; OA, Octylammonium; PCMs, Phase-change materials; PXRD, Powder X-ray diffraction; TDA, Tetradecylammonium; TES, Thermal energy storage; UDA, Undecylammonium.